\documentclass[aps,pra, two column,10pt,superscriptaddress,longbibliography,nofootinbib]{revtex4-2}
\usepackage{etex}
\usepackage{amsmath,amssymb,amsthm}
\newcommand{\ba}{\[\begin{aligned}}
\newcommand{\ea}{\end{aligned}\]}
\usepackage[colorlinks=true,citecolor=blue,urlcolor=blue]{hyperref}
\usepackage[pdftex]{graphicx}
\usepackage{times,txfonts}
\usepackage{braket}
\usepackage{color}
\usepackage{physics}
\usepackage{natbib}
\usepackage{amsmath,blkarray}
\usepackage{mathtools}
\usepackage{latexsym}
\usepackage{tabularx, booktabs}
\usepackage{graphics,epstopdf}
\usepackage{graphicx}
\usepackage{float}
\usepackage{multirow}
\usepackage{graphicx}
\usepackage{amsfonts}
\usepackage{cleveref}
\usepackage{comment}
\usepackage{subcaption}
\usepackage{pifont}
\usepackage{caption}
\usepackage{booktabs}  
\usepackage{pifont}   
\usepackage[table]{xcolor} 
\usepackage{subcaption}
\usepackage[T1]{fontenc}
\usepackage{color,soul}

\newcommand{\be}{\begin{equation}}
\newcommand{\ee}{\end{equation}}

\newcommand{\I}{\mathbb{I}}

\newcommand{\na}{\nonumber}

\usepackage{xcolor}
\definecolor{darkgreen}{RGB}{0,100,0}

\date{May 2026}

\begin{document}

\title{Does quantum  wave--particle duality relation warrant nonclassicality? }

\author{Vishnu Purushothaman}
\email{vishnu_purushothaman@icloud.com }
\affiliation{Department of Physics, Indian Institute of Technology Hyderabad, Kandi, Sangareddy, Telangana-502284, India.}

\author{Akarshit Baranwal}
\email{akarshitbaranwal@gmail.com}
\affiliation{Department of Physics, Indian Institute of Technology Hyderabad, Kandi, Sangareddy, Telangana-502284, India.}

\author{A. K. Pan}
	\email{akp@phy.iith.ac.in}
	\affiliation{Department of Physics, Indian Institute of Technology Hyderabad, Kandi, Sangareddy, Telangana-502284, India.}    
	
\begin{abstract}
We answer this question affirmatively. Wave--particle duality captures quantum complementarity via a trade-off between which-path information and interference visibility. Although the standard quadratic duality relation is operationally valid, it does not certify the nonclassical nature of it. We address this question within the ontological model framework, taking preparation noncontextuality (PNC) as the criterion for classicality. We show that any PNC model satisfies a trade-off relation that differs from the standard quadratic relation. This yields an experimentally testable region for the plane formed by the which-path information and interference visibility, beyond which the quantum duality relation certifies nonclassicality.
\end{abstract}

\pacs{} 
	\maketitle

\section{Introduction}

Wave--particle duality has been a defining feature of quantum theory since its inception, challenging the classical assumption that a physical system can simultaneously exhibit fully defined wave-like and particle-like properties \cite{bokulich17}. Bohr's principle of complementarity holds that experimental arrangements optimized for observing interference and those optimized for determining which path a quantum system takes are mutually exclusive, yet yield complementary descriptions of the same system \cite{bohr28}. Quantitative complementarity relations formalize this trade-off by bounding the values that interference visibility and path distinguishability can attain simultaneously \cite{englert96, wootters79}. Although complementarity is often discussed in connection with the Heisenberg uncertainty principle, the two impose distinct constraints. The uncertainty principle limits how sharply incompatible observables can be defined in a given quantum state, whereas complementarity concerns how the choice of experimental arrangement limits the information that can be obtained.

In the Mach--Zehnder (MZ) interferometer, Greenberger and Yasin \cite{yasin88} introduced the quantitative trade-off relation
$P^2+V^2\leq 1$, where the predictability $P$ captures the \emph{a priori} which-path bias in the input state and $V$ denotes the interference visibility. Jaeger \emph{et al.} \cite{jaeger95} subsequently argued that a faithful notion of particle character must account not only for nonzero predictability, but also for correlations established between the path degree of freedom and an explicit which-path detector. 

This motivated Englert to quantify the which-path information using the path distinguishability $D$ and subsequently derive the complementarity relation $D^2 + V^2 \leq 1$ \cite{englert96}. The which-path information is stored by allowing the detector qubit to interact with the path qubit. Path distinguishability is then quantified by performing the minimum-error state discrimination (MED) on the detector states. Over the years, numerous theoretical and experimental works have investigated and demonstrated the quadratic complementarity relation of wave--particle duality \cite{cho21, yang24, liu25, siddiqui17, qian18, liu09, lu20, li12, jiang26, nori22, banaszek13}. A connection between wave--particle duality and the entropic uncertainty relation has been established \cite{coles14, coles16}, and, recently, wave--particle duality has been linked to semi-device-independent security \cite{pawlowski26}. 

We note here that although the standard quadratic duality relation is operationally valid, it does not warrant the nonclassical nature of it. Interestingly, the extreme cases of the quadratic trade-off relation are trivially classical. In the case of symmetric beam splitters, by attaching the path qubit to orthogonal detector states, the which-path information can be completely extracted, yielding distinguishability $D=1$ and visibility $V=0$. Whereas for identical detector states, the path qubit exhibits wave behavior with maximum visibility $V=1$, while the which-path information vanishes, yielding the path distinguishability $D=0$. In the non-extremal cases, whether the classical model satisfies the quadratic relation has been a longstanding open question. 

% Therefore, it has been a longstanding open question as to what exactly constitutes the nonclassicality in the wave-particle duality relation.
In this work, we investigate the nonclassicality of wave--particle duality. Here, by classicality, we mean the existence of a preparation-noncontextual (PNC) ontological model. We probe  whether a PNC model can reproduce the quantum trade-off between path distinguishability \(D\) and interference visibility \(V\). In a standard MZ interferometer, we consider two distinct preparations that give rise to the same quantum duality relation. However, the description of these operational scenarios in a PNC model leads to a different (classical) duality relation. This identifies the region of the \((D,V)\) plane in which quantum predictions violate the PNC bound and thereby certify nonclassicality.

\section{The wave--particle duality}

\begin{figure*}[!t]
\centering
    \begin{minipage}[t]{0.48\textwidth}
        \centering
    \includegraphics[width=\linewidth,height=4.2cm]{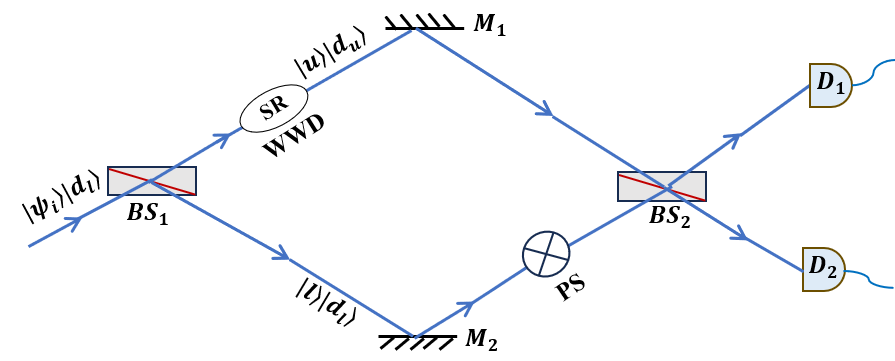}
        \caption{Closed MZ setup for probing wave--like nature, where SR represents a spin rotator.   }
        \label{fig: MZ-wave}
    \end{minipage}
    \hfill
    \begin{minipage}[t]{0.48\textwidth}
        \centering
        \includegraphics[width=\linewidth,height=4.2cm]
        {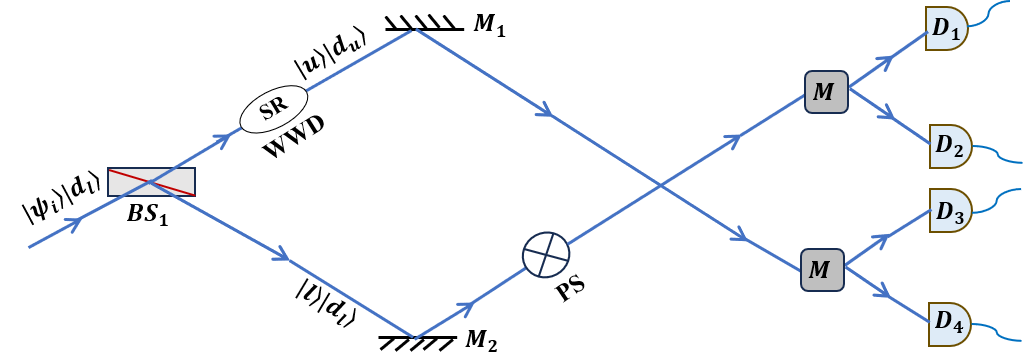}
        \caption{Open MZ setup for probing particle-like nature.  }
        \label{fig: MZ-particle}
    \end{minipage}
 \end{figure*}

We consider the MZ setup to quantify the path distinguishability $D$ and interference visibility $V$. The MZ setup illustrated in Fig. \ref{fig: MZ-wave} comprises two beam splitters, BS$_1$ and BS$_2$, a spin rotator (SR) that acts as a which-way detector (WWD), a phase shifter (PS) and two detectors, $D_1$ and $D_2$. In our MZ setup, the experimentalist randomly chooses one of two preparations of path-detector states $\ket{\psi_i}\ket{d_l}$ or $\ket{\psi_i} \ket{d_l^\perp} $. The path qubit initially prepared as $\ket{\psi_i}$, after passing through BS$_1$, takes two possible paths denoted by $\ket{u}$ and $\ket{l}$ with probabilities $q$ and $1-q$, respectively. The upper and lower spatial paths are marked by the detector states $\ket{d_u}$ and $\ket{d_l}$, where the subscript $u$ $(l)$ denotes the upper (lower) path. The SR in the upper path rotates the detector qubit initialized in $\ket{d_l} $ to $\ket{d_u}$ or $\ket{d_l^\perp} $ to $\ket{d_u ^\perp}$. We note that for both pairs of detector states, the overlap or confusability $c$ is given by $|\braket{d_u}{d_l}|^2 = \left|\braket{d_u ^\perp}{d_l ^\perp} \right|^2 = c$. If the experimentalist chooses the path-detector state $\ket{\psi_i}\ket{d_l}$, the path-detector state after the SR is 
\begin{align}
    \ket{\psi}  & = i \sqrt{q} \ket{u}\ket{d_u} + \sqrt{1-q} \ket{l}\ket{d_l}  \label{psi}.
\end{align}
The PS adds a phase $e^{i\phi}$ in the lower path, and the beam splitter BS$_2$ recombines the upper and lower paths. The interference of two spatial paths is then quantified by the visibility $V$ given by
\begin{align}
    V= 2 \sqrt{q(1-q)c}\label{V}
\end{align}
The detailed calculation is deferred to Appendix \ref{appendix: visibility}. It can be clearly seen that the visibility remains unchanged for orthogonal preparation of the path-detector state $\ket{ \psi _i} \ket{ d_l ^\perp}$, since $\left|\braket{d_u ^\perp}{d_l ^\perp} \right|^2 = c$.

To probe the which-path information, the second beam splitter BS$_2$ is removed, as shown in Fig. \ref{fig: MZ-particle}. The spin analyzer then performs a Helstrom measurement $M$ \cite{helstrom69}. The path distinguishability is then quantified from the intrinsic distinguishability $D$ between the detector states $\ket{d_u}$ and $\ket{d_l}$ where
\begin{align}
    D = \sqrt{1 - 4 q(1-q) c} \label{D}
\end{align}
The detailed calculation is deferred to Appendix \ref{appendix: med}. Note that the state discrimination problem for a pair of detector states $\{ \ket{d_u}, \ket{d_l}\}$ is equivalent to the orthogonal counterpart $\left\{ \ket{d_l ^\perp}, \ket{d_u ^\perp} \right\}$, with the measurement outcomes interchanged. Thus, if the experimentalist chooses the preparation $\ket{\psi_i} \ket{d_l^\perp}$, then the intrinsic distinguishability derived from the Helstrom success probability remains identical to Eq. (\ref{D}). Now the $D$ and $V$ from Eqs. (\ref{V}) and (\ref{D}) verify the quadratic complementarity relation
\begin{align}
D^2 + V^2 \leq 1 \label{qudratic reln}
\end{align}

where the equality holds for pure states. Since the pair of detector states $\left\{ \ket{d_u}, \ket{d_l} \right\}$ and $\left\{ \ket{d_u ^\perp}, \ket{d_l ^\perp} \right\}$ have equal overlap, the visibility and distinguishability remain operationally identical. This motivates us to consider two operationally equivalent preparations $P_1$ and $P_2$ for maximally mixed detector states in quantum theory.
\begin{align}
    P_1: \quad \frac{1}{2} \left( \ketbra{d_u}{d_u} + \ketbra{d_u ^\perp}{d_u ^\perp}  \right)  &= \frac{\I}{2} \na \\
    P_2: \ \quad \frac{1}{2} \left( \ketbra{d_l}{d_l} + \ketbra{d_l ^\perp}{d_l ^\perp}  \right) & = \frac{\I}{2} \label{op equiv}
\end{align}
% \begin{align}
%     P_1; \quad \frac{1}{2} \left( \ketbra{d_i}{d_i} + \ketbra{d_i ^\perp}{d_i ^\perp}  \right)  = \frac{\I}{2}, \quad \forall \ i \in \{u,l\} \label{op equiv}
% \end{align}
We make use of this operational equivalence to define a noncontextual ontological model for wave--particle duality. Then we establish a noncontextual trade-off relation for distinguishability and visibility.

\section{Preparation noncontextuality}

In the ontological model, let the preparation procedure $P$ for preparing the state $\rho$ be represented by the probability distribution $\mu_\rho (\lambda | P)$, where $\int _{\Lambda} \mu _{\rho}(\lambda | P) d\lambda =1 $. Here, $\lambda$ is the ontic state sampled from the distribution $\mu_ \rho (\lambda |P)$, defined in the ontic space $\Lambda$. The measurement procedure $M$ realizing an outcome $k$ is represented by the response function $\xi (k| M, \lambda)$ such that $\sum _{k} \xi (k| M, \lambda) = 1$. The Born rule of quantum theory is then realized by $\Tr [ M \rho] = \int _\Lambda \mu _\rho(\lambda | P) \xi (k| M, \lambda) d\lambda $. By Leibniz's principle, operationally equivalent preparations in quantum theory are assumed to remain operationally equivalent in the ontological model \cite{spekken05}. Let $P$ and $P'$ be two operationally equivalent procedures for preparing the state $\rho$. Then the ontological model is assumed to be PNC for all the measurements $M$ if
% Therefore, we assume the ontological model is PNC for two operationally equivalent preparations of maximally mixed detector states in Eq. (\ref{op equiv}). This yields
\begin{align}
    p(k|P, M) = p(k|P', M) \ \forall M,k \implies \mu_{\rho} (\lambda| P) \equiv \mu_{\rho} (\lambda| P')  \label{pnc assump}
\end{align}
We now discuss the noncontextuality in the duality relation.

\subsection{Duality relation in the PNC model}

The preparation of a pair of orthogonal detector qubit states $\ket{d_i}$ and $\ket{d_i^{\perp}}$, where $i \in \{ u,l\}$, is represented by the probability distributions $\mu_{d_i} (\lambda)$ and $\mu_{d_i^{\perp}} (\lambda)$. Now $\mu_{d_i} (\lambda)$ is defined over the ontic support $\Lambda_{d_i}$, where $\Lambda_{d_i} := \{ \lambda \in \Lambda| \mu _{d_i} (\lambda) > 0 \}$. Similarly, the ontic support $\Lambda_{d_i ^\perp}$ is defined. For the measurement $M_i := \left\{ \ketbra{d_i}{d_i}, \ketbra{d_i ^\perp}{d_i ^\perp} \right\}$, the response function $\xi ( d_i | M_i, \lambda)$ is equal to $1$ for $\lambda$ in the ontic support of $\Lambda_{d_i}$ and zero otherwise. Reproducing the Born rule for orthogonal detector states requires

\begin{align}
    \left| \braket{d_i }{d_i ^{\perp}} \right| ^2&= \int _{\Lambda} \mu_{d_i ^\perp} (\lambda) \ \xi ( d_i | M_i, \lambda) d\lambda =0, \quad \forall \ i \in \{u,l\} \label{ortho condn}
\end{align}

Since $\mu_{d_i ^\perp} (\lambda) >0$, for $\lambda \in \Lambda_{d_i ^\perp}$, Eq. (\ref{ortho condn}) implies that the intersection $\Lambda_{d_i} \cap \Lambda_{d_i^{\perp}}$ has measure zero. Hence, orthogonal states have disjoint ontic support and $\Lambda_{d_i} \cup \Lambda_{d_i ^\perp} \equiv \Lambda $. From the assumption of PNC in Eq. (\ref{pnc assump}), two operationally equivalent preparations $P_1$ and $P_2$ in Eq. (\ref{op equiv}) are represented by the same distribution in the ontological model.
\begin{align} 
   P_1: \quad \frac{1}{2}\mu_{d_u}(\lambda)+\frac12 \mu_{d_u^\perp} (\lambda) & = \mu_{ \frac{\I}{2}}(\lambda) \na\\
   P_2: \quad \frac{1}{2}\mu_{d_l}(\lambda)+\frac12 \mu_{d_l ^\perp} (\lambda) & = \mu_{\frac{\I}{2}} (\lambda) \label{op equv OM}
\end{align}

By this assumption of PNC, every ontic state lying in the support of $\mu _{d_i} (\lambda)$ and $\mu _{d_i ^\perp}(\lambda)$ lies in the support of $\mu_{\frac{\I}{2}}(\lambda) $, spanning the complete ontic space $\Lambda$. As shown in \cite{leifer13}, the PNC model is maximally $\psi-$epistemic , with the nonorthogonal detector states having identical overlap $c$ in both quantum and classical theory. This yields
\begin{align}
    \int _{\Lambda _{d_u}}  \mu_{d_l} (\lambda) d\lambda = \int _{\Lambda _{d_u ^\perp}} \mu_{d_l  ^{\perp}} (\lambda) d\lambda = c \label{OM overlaps}
\end{align}

We now derive the optimal success probability for a PNC model in the MED task. 

Let the preparations represented by $\mu_{d_u} (\lambda) $ and $\mu_{d_l} (\lambda) $ be chosen with probabilities $q$ and $1-q$. From each probability distribution, the ontic state $\lambda$ is  sampled according to the conditional probabilities $p( \lambda| \mu_{d_u}) := \mu_{d_u} (\lambda) $ and $p( \lambda| \mu_{d_l})  :=\mu _{d_l} (\lambda) $. The probability at which the ontic state $\lambda$ is sampled from both distributions is given by
\begin{align}
    p(\lambda) = q \mu_{d_u} (\lambda) + (1-q) \mu_{d_l} (\lambda)
\end{align}
If $p( \mu_{d_u} | \lambda) > p( \mu_{d_l} | \lambda)$, then $\lambda$ is inferred to be sampled from the distribution $\mu_{d_u}(\lambda)$; otherwise, $\mu_{d_l}(\lambda)$ \cite{spekken18, pan22}. By taking the average across the complete ontic space $\Lambda$, the average success probability of correctly identifying the distribution of $\lambda$ is given by
\begin{align}
    P _C & \leq  \int _{\Lambda} \max \ \{p(\lambda) p(\mu_{d_u} | \lambda ),  \ p(\lambda) p(\mu_{d_l} | \lambda )\} \ d\lambda\\
    & \leq 1 - \int _{\Lambda} \min \ \{p(\lambda) p(\mu_{d_u} | \lambda ),  \ p(\lambda) p(\mu_{d_l} | \lambda )\} \ d\lambda 
\end{align}
 where over the entire ontic space the probability of getting $\lambda$ is $1$, given by $\int _{\Lambda} p (\lambda) d\lambda = 1$. By Bayesian inversion, we obtain 
\begin{align}
    P _C & \leq  1 - \int _{\Lambda} \min \ \{q \mu_{d_u} (\lambda),  \ (1-q) \mu_{d_l} (\lambda)\} \ d\lambda
\end{align}

The integral is evaluated by dividing the ontic space $\Lambda$ into four regions: $\Lambda_1 := \Lambda_{d_u} \setminus \Lambda_{d_l}$, \  $\Lambda_2 := \Lambda_{d_l} \setminus \Lambda_{d_u}$, \ $\Lambda_3 := \Lambda \setminus (\Lambda_{d_u} \cup \Lambda_{d_l}) $ and $\Lambda_{4} := \Lambda_{d_u} \cap \Lambda_{d_l}$, where $\Lambda_1 \cup \Lambda_2 \cup \Lambda_3 \cup \Lambda_4 \equiv \Lambda$. For the region $\Lambda_1$, $\Lambda_2$ and $\Lambda_3$ at least one of the probability distributions $\mu_{d_u} (\lambda)$ and $\mu _{d_l} (\lambda)$ vanishes, evaluating the integral to zero. Therefore, the integrand has a nonzero support only on $\Lambda_{4} $, giving
\begin{align}
    P_C & \leq  1 - \int _{\Lambda_{d_u} \cap \Lambda_{d_l}} \min \ \{q \mu_{d_u} (\lambda),  \ (1-q) \mu_{d_l} (\lambda)\} \ d\lambda
\end{align}

From the orthogonality condition in Eq. (\ref{ortho condn}), for $\lambda$ in support of $\Lambda_{d_u} \cap \Lambda_{d_l}$, the probability distribution $\mu _{d_u ^\perp } (\lambda) = \mu _{d_l ^\perp } (\lambda) = 0$. Thus, the PNC condition in Eq. (\ref{op equv OM})  gives $\mu_{d_u} (\lambda) \equiv \mu_{d_l} (\lambda)  \equiv 2 \mu _{\frac{\I}{2}} (\lambda) $. The success probability simplifies to
\begin{align}
    P_C & \leq  1 - \min \ \{q, 1-q \} \int _{ \Lambda_{d_u} \cap \Lambda_{d_l}}  2 \mu _{\frac{\I}{2}}(\lambda)  \ d\lambda \label{eqn2}
\end{align}

We now prove $ \int _{ \Lambda_{d_u} \cap \Lambda_{d_l}}  2 \mu _{\frac{\I}{2}} (\lambda) \ d\lambda = c$. From Eq. (\ref{OM overlaps}), as the probability distribution $\mu_{d_l} (\lambda)$ vanishes outside the support $\Lambda_{d_l}$, we have
\begin{align}
    c =  \int _{ \Lambda_{d_u}  } \mu_{d_l} (\lambda) d\lambda = \int _{ \Lambda_{d_u} \cap \Lambda_{d_l} } \mu_{d_l} (\lambda) d\lambda 
\end{align}
For $\lambda \in \Lambda_{d_u} \cap \Lambda_{d_l} $, the PNC condition in Eq. (\ref{op equv OM}) yields $\mu_{d_u} (\lambda) \equiv \mu_{d_l} (\lambda)  \equiv 2 \mu _{\frac{\I}{2}} (\lambda) $. This gives

\begin{align}
    c =  2\int _{\Lambda_{d_u} \cap \Lambda_{d_l} }  \mu _{ \frac{\I}{2} } (\lambda) d\lambda \label{confusability}
\end{align}
Finally, the success probability in Eq. (\ref{eqn2}) simplifies to
\begin{align}
    P_C & \leq  1 - \min \ \{q, 1-q \} \  c \label{OM succ probab}
\end{align}

We note that Eq. (\ref{OM succ probab}) has been derived for $q = 1/2$ in \cite{spekken18} and for general $q$ in \cite{pan22}. We now link this success probability with Englert's definition of path distinguishability $D$.

The intrinsic distinguishability between the detector states in quantum theory is given by the Helstrom success probability in Eq. (\ref{helstrom succ probab}) of Appendix \ref{appendix: med}.
\begin{align}
    P_Q = \frac{1}{2} \Big( 1 + D \Big)
\end{align}
Under the requirement that the PNC model reproduces the operationally derived Helstrom success probability, $P_C= P _Q$,  we find the path distinguishability as
\begin{align}
    D \leq 1 - 2 \min \ \{q, 1-q \} \ c \label{om D1}
\end{align}
The equality is satisfied when the intrinsic distinguishability coincides with the weighted variational distance $D_c ( d_u, d_l)$ in Appendix \ref{appendix: variat}. Similarly, we assume that the PNC model reproduces the operationally derived visibility in Eq. (\ref{V}). Now the visibility in Eq. (\ref{V}) can be alternatively written as
\begin{align}
    V^2 = 4 \min \{ q, 1-q \} \max \{ q, 1-q \} \ c \label{om V^2 1}
\end{align}

% where the equality holds for $q=1/2$. The inequality indicates that the squared visibility can never be greater than the overlap of detector states. 
By substituting Eq. (\ref{om V^2 1}) into Eq. (\ref{om D1}), we obtain the wave--particle complementarity relation in a PNC model.
\begin{align}
    D + \frac{V^2}{2 \max \{ q, 1-q \}} \leq 1 \label{om reln}
\end{align}
For $q=1/2$, the complementarity relation simplifies to
\begin{align}
    D + V^2 \leq 1 \label{om reln simpler}
\end{align}
\begin{figure}[h!]
   \centering
 \captionsetup{justification=centering}
\includegraphics[width=\linewidth,height=6cm]
        {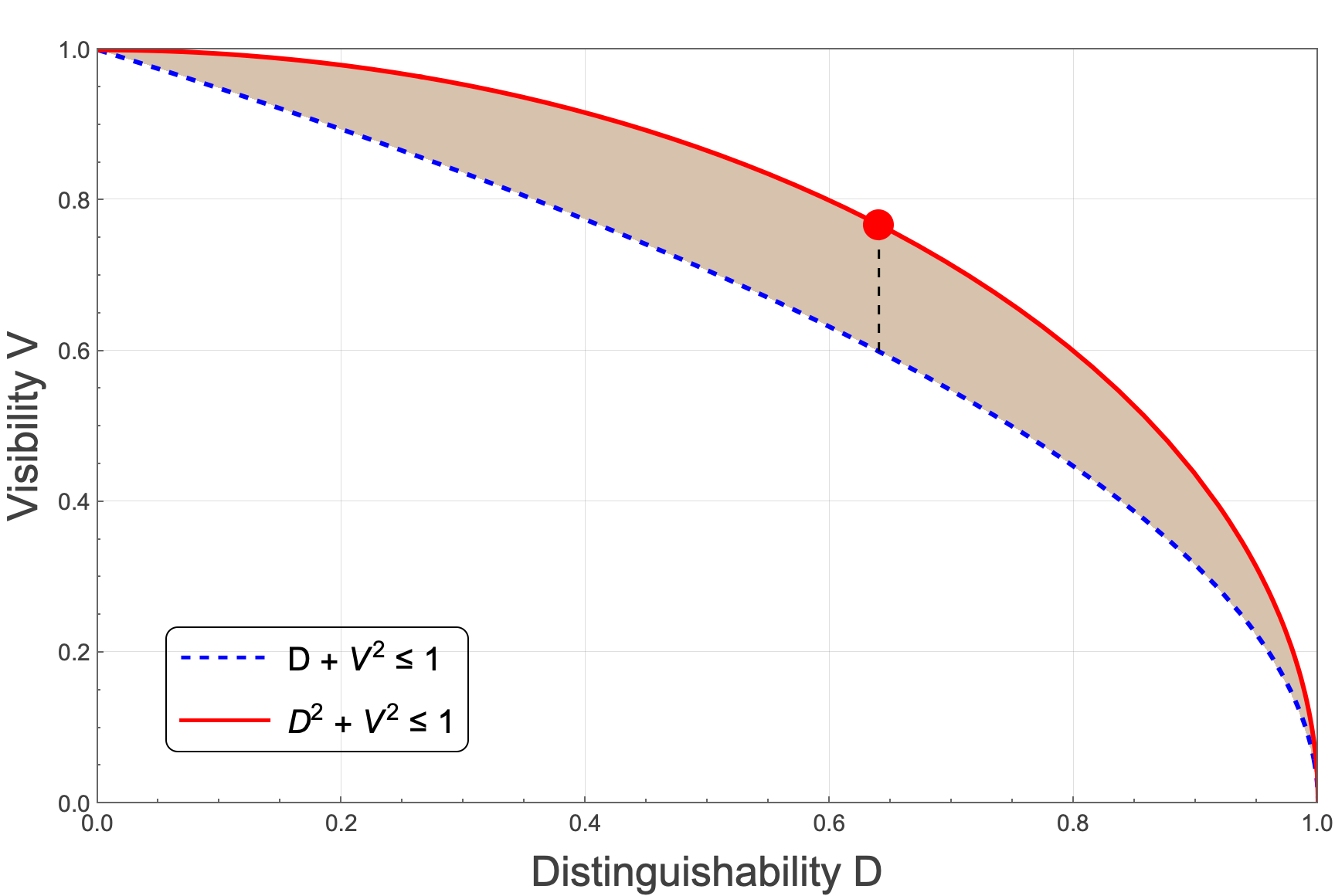} 
\caption{The shaded brown area corresponds to the nonclassical region for $q=1/2$. The vertical dashed line at $D = 0.6404$ indicates the maximum quantum gap of $\Delta V = 0.168$. }
\label{fig: complementarity reln}
\end{figure}

\subsection{Nonclassical $(D,V)$ region}

Both the complementarity relations in Eqs. (\ref{qudratic reln}) and (\ref{om reln simpler}) are plotted in Fig. \ref{fig: complementarity reln}. The brown-shaded region between the solid and dashed lines gives the nonclassicality region. To find the maximum quantum gap at a given $D$, we subtract the two complementarity relations, giving $\Delta V = \sqrt{1 - D^2} - \sqrt{1-D}$. It is then maximized with respect to $D$. The maximum quantum gap of $\Delta V = 0.168$ occurs at distinguishability $D = 0.6404$.

\subsection{Related works} 

Catani \emph{et al.} \cite{spekken23} have formulated a noncontextual trade-off relation between predictability and visibility as $P + V \leq 1$. In their MZ setup, the which-path information is given by the predictability $P$. Unlike path distinguishability, the predictability is the \textit{a priori} information available to the experimentalist. On the other hand, the path distinguishability is the \textit{a posteriori} information inferred from the detector states. Therefore, the linear relation of Catani \emph{et al.} captures the nonclassicality in the quadratic complementarity relation $P^2 + V^2 \leq 1$ introduced by Greenberger and Yasin in \cite{yasin88}. This is fundamentally different from the noncontextual trade-off relation in Eq. (\ref{om reln}), where the which-path information is quantified by path distinguishability.

\section{Discussion}

The wave and particle-like behavior are complementary properties of any quantum system. In the MZ setup, the which-path information or particle-like behavior is measured by either predictability or the path distinguishability inferred from the detector states. As experimental measurements require the interaction of the path qubit with the detector qubit, which serves as the meter, the quadratic complementarity relation $D^2 + V^2 \leq 1$ is completely experimentally testable. But what constitutes nonclassicality in this quadratic complementarity relation has been a longstanding open question.

We establish an operational equivalence in the MZ setup by choosing two preparations of path-detector states. Here, PNC is considered as the notion of classicality in the ontological model. We subsequently derive a noncontextual trade-off relation $D +V^2 \leq 1$ for $q=1/2$. Any form of nonclassicality lies in the brown-shaded region in Fig. \ref{fig: complementarity reln}. We note that our relation serves differently from the noncontextual trade-off relation introduced in \cite{spekken23}, where the which-path information is measured by predictability.

% We establish an operational equivalence by allowing the spin rotator ( the WWD) to randomly rotate the detector state to $ \left\{ \ket{d_u}, \ket{d_l} \right\} $ or $ \left\{ \ket{d_u^\perp}, \ket{d_l^\perp} \right\} $, such that the path distinguishability and visibility remain operationally identical. This leads to our noncontextual trade-off relation $D +V^2 \leq 1$. Any form of nonclassicality lies outside this region, as shown in Fig. \ref{fig: complementarity reln}. We note that our relation serves differently from the noncontextual trade-off relation introduced in \cite{spekken23}, where the which-path information is measured by predictability. \\

\emph{Acknowledgments:-}
A.B. acknowledges funding from the DST-Inspire fellowship No. DST/INSPIRE Fellowship/2023/IF210650, Govt. of India.

\appendix

\section{ Derivation of visibility and path distinguishability for two equivalent preparations}

\subsection{Visibility}\label{appendix: visibility}

In our MZ setup, the experimentalist randomly chooses one of two preparations of path-detector states $\ket{\psi_i} \ket{d_l}$ and $\ket{ \psi_i } \ket{d_l^\perp}$. We now discuss the calculation of visibility for the path-detector state $\ket{\psi_i} \ket{d_l}$. As shown in Fig. \ref{fig: MZ-wave}, the probabilities $p(\pm)$ are calculated from the counts at the detectors $D_1$ and $D_2$. After the WWD, the PS adds a phase $e^{i \phi}$ in the lower path and the state becomes $\ket{\psi}_{PS} = i \sqrt{q} \ket{u}\ket{d_u} + e ^{i \phi} \sqrt{1-q} \ket{l}\ket{d_l} $. The second beam splitter BS$_2$ performs the measurement $B \otimes \I$, where $B = B ^+ - B ^{-} $. The projectors are defined in the basis $B^\pm=\ketbra{\psi_\pm}{\psi_\pm}$, where
\begin{align}
    \ket{\psi_\pm}=\frac{1}{\sqrt{2}} \Big( \ket{u} \mp i  \ket{l} \Big)
\end{align}

The probabilities inferred from the counts of the detectors are calculated as $p(\pm ) = \Tr [ B^\pm \otimes \I \ \ketbra{\psi}{\psi}_{PS}]$, where
\begin{align}
    p(\pm) = \frac{1}{2} \Big( 1 \pm 2 \sqrt{q(1-q) c} \ \cos (\phi - \eta) \Big) \label{visibility probab}
\end{align}

where $\eta$ is the phase of the inner product $\braket{d_l}{d_u} = e^{i\eta} \sqrt{c} $. Now, the interference visibility $V$ is defined as
\begin{align}\label{V defn}
    V   = \max_{\phi} \ |p(+) - p(-)| 
\end{align}
Substituting the probabilities $p(\pm)$ into the above equation, we obtain 
\begin{align}
     V  = 2 \sqrt{q(1-q) c} 
\end{align}
We note that for the path-detector state $\ket{\psi_i} \ket{d_l^\perp} $, the visibility remains the same because $\left| \braket{d_u^\perp}{d_l ^\perp} \right|^2  = c$. Thus, the visibility remains operationally equivalent for both the preparations of $\ket{\psi_i} \ket{d_l}$ and  $\ket{\psi_i} \ket{d_l^\perp} $.  

\subsection{Path distinguishability}\label{appendix: med}

Here we derive the optimal measurement to distinguish the detector states $\ket{d_u}$ and $\ket{d_l}$. Let $M^+$ and $M^-$ be the projectors associated with distinguishing the detector states $\ket{d_u}$ and $\ket{d_l}$. The success probability is given by
\begin{align}
    P_Q = \Tr [ q \ketbra{d_u}{d_u} M^+ + (1-q) \ketbra{d_l}{d_l} M^-]
\end{align}

Using the completeness condition $M^+ + M^- =\I$, we get
\begin{align}
    P_Q = (1-q)  +  \Tr \left[ \Big( q \ketbra{d_u}{d_u}  - (1-q) \ketbra{d_l}{d_l} \Big) M^+ \right]
\end{align}

Let the pure state $\ket{d_u}$ and $\ket{d_l}$ be represented by the dichotomic observable $\hat{\sigma}_{d_u}$ and $\hat{\sigma}_{d_l}$, respectively. Substituting the projector $M^\pm = (1/2)( \I \pm M)$, we obtain

\begin{align}
    P_Q  = \frac{1}{2} +\frac{1}{4} \Tr \Big[ M \big( q \hat{\sigma}_{d_u} - (1-q) \hat{\sigma}_{d_l} \big) \Big] \label{eqn1}
\end{align}

Using the optimization, we define the observable $M$ as $ M = \big(q \hat{\sigma}_{d_u} - (1-q) \hat{\sigma}_{d_l} \big)/ \omega$, where $\omega$ is the scaled-Frobenius norm, and $\omega = || q \hat{\sigma}_{d_u} - (1-q) \hat{\sigma}_{d_l} ||_2$. The scaled-Frobenius norm $|| .||_2$ for any arbitrary observable $O$ in $d$-dimensional Hilbert space is given by
\begin{align}\label{frobenius norm}
    || O ||_2 = \sqrt{ \frac{1}{d} \Tr [ O O^{\dagger}]}
\end{align}

As the observable $M$ is dichotomic, $M^2 = \I$ and the success probability in Eq. (\ref{eqn1}) becomes
\begin{align}
    P_Q = \frac{1}{2} \Big( 1 + \omega \Big) \equiv \frac{1}{2} \Big( 1 + D \Big) \label{helstrom succ probab}
\end{align}

The norm $\omega$ solely determines the intrinsic distinguishability between the detector states $\ket{d_u}$ and $\ket{d_l}$. For convenience, we take $\omega = D$. From Eq. (\ref{frobenius norm}), we find 
\begin{align}
    D &= \sqrt{\frac{1}{2} \Tr \big[ (q \hat{\sigma}_{d_u} - (1-q) \hat{\sigma}_{d_l} ) (q \hat{\sigma}_{d_u} - (1-q) \hat{\sigma}_{d_l} ) ^\dagger \big]} \\
    & =\sqrt{q^2 + (1-q)^2 - q (1-q)  \Tr \big[ \hat{\sigma}_{d_u} \hat{\sigma}_{d_l} \big]} \label{omega eqn1}
\end{align}
By expressing the spin qubit state $\ket{d_u}$ and $\ket{d_l}$ in density matrix form, we express $\Tr[ \hat{\sigma}_{d_u} \hat{\sigma}_{d_l}]$ in terms of overlap $c$ as shown below. 
\begin{align}
    \Tr[\hat{\sigma}_{d_u} \hat{\sigma}_{d_l}] & = \Tr \left[ (2 \rho_{d_u} - \mathbb{I})( 2 \rho_{d_l}  - \mathbb{I}) \right] \\
    & = 4 c- 2 \label{Tr[chiZ]}
\end{align}
Substituting Eq. (\ref{Tr[chiZ]}) into Eq. (\ref{omega eqn1}), we obtain the distinguishability
\begin{align}\label{intrinsic distinguish}
    D  = \sqrt{ 1 - 4 q(1-q) c}
\end{align}

Now, if the experimentalist prepares the path-detector state $\ket{\psi_i} \ket{d_l ^\perp}$, the projectors $M^+ $ and $M^-$ distinguish the detector states $\ket{d _l ^\perp}$ and $\ket{d _u ^\perp}$ with a success probability of $P_Q$. Thus, the discrimination of a pair of detector states $\{ \ket{d_u}, \ket{d_l} \}$, is equivalent to discriminating their orthogonal pair $\left\{ \ket{d_l ^\perp}, \ket{d_u ^\perp} \right\}$, with the measurement outcomes interchanged. Since their overlap remains the same, the intrinsic distinguishability derived from the success probability remains unchanged.  

\section{Distinguishability from the ontological model} \label{appendix: variat}

The distinguishability is calculated using the $L1$ norm of the weighted difference between two probability distributions $\mu _{d_u} (\lambda)$ and $\mu_{d_l} (\lambda)$, prepared with probabilities $q$ and $1-q$ respectively. This gives
\begin{align}
    D_c ( d_u, d_l) = \int _{\Lambda} \left| q \mu _{d_u} (\lambda) - (1-q) \mu _{d_l} (\lambda) \right| d\lambda
\end{align}
For $q=1/2$, $D_c ( d_u, d_l)$ reduces to the variational distance. Using the identity $| f(x) - g(x) | = f(x) + g(x)- 2 \min \{ f(x), g(x) \}$, for any two nonnegative functions $f(x)$ and $g(x)$, we get
\begin{align}
    D_c ( d_u, d_l) = 1 - 2 \int _{\Lambda} \min \{ q \mu _{d_u} (\lambda), (1-q) \mu _{d_l} (\lambda) \} \ d\lambda
\end{align}

where $\int _{\Lambda} \Big( q \mu _{d_u} (\lambda) + (1-q) \mu _{d_l} (\lambda) \Big) d\lambda  = 1$. The integral is evaluated by dividing the ontic space into four regions: $\Lambda_1 := \Lambda_{d_u} \setminus \Lambda_{d_l}$, $\Lambda_2 := \Lambda_{d_l} \setminus \Lambda_{d_u}$, $\Lambda_3 := \Lambda \setminus (\Lambda_{d_u} \cup \Lambda_{d_l})$ and $\Lambda_4 := \Lambda_{d_u} \cap \Lambda_{d_l}$, where $\Lambda_1 \cup \Lambda_2 \cup \Lambda_3 \cup \Lambda_4 \equiv \Lambda$. The integral vanishes for one of the probability distributions $\mu_{d_u} (\lambda)$ and $\mu _{d_l} (\lambda)$ in the region $\Lambda_1$, $\Lambda_2$ and $\Lambda_3$. This yields
\begin{align}
    D_c ( d_u, d_l) = 1 - 2 \int _{\Lambda_{d_u} \cap \Lambda_{d_l}} \min \{ q \mu _{d_u} (\lambda), (1-q) \mu _{d_l} (\lambda) \} \ d\lambda
\end{align}
For $\lambda \in \Lambda_{d_u} \cap \Lambda_{d_l}$, the PNC condition in Eq. (\ref{op equv OM}) gives $\mu_{d_u} (\lambda) \equiv \mu_{d_l} (\lambda)  \equiv 2 \mu _{\frac{\I}{2}} (\lambda) $. The weighted variational distance becomes
\begin{align}
    D_c ( d_u, d_l) = 1 - 2 \min \{ q, (1-q)\} \int _{\Lambda_{d_u} \cap \Lambda_{d_l}} 2 \mu _{\frac{\I}{2}} (\lambda)  \ d\lambda
\end{align}
From Eq. (\ref{confusability}) we obtain 
\begin{align}
    D_c ( d_u, d_l) = 1 - 2 \min \{ q, (1-q)\} \ c \label{om D2}
\end{align}
From the distinguishability derived from the Helstrom success probability in Eq. (\ref{om D1}),  we obtain  $D \leq D_c ( d_u, d_l) $.
% The weighted variational distance in Eq. (\ref{om D2}) is identical to the distinguishability derived from the Helstrom success probability for the MED task, in Eq. (\ref{om D1}). This yields $D \leq D_c ( d_u, d_l) $.

\end{document}